# Fully cladded thin-film lithium niobate soliton microcombs for optical frequency division

Min Wang[1], Chenyang Cao[1], Xinrui Luo[1], Zhenyu Xie[1], Hengwei Zhang[1], Zhen Li[1], Yiming Lei[1], Zeyu Luo[2], Zhendong Zhu[1], Cheng Wang[2], Qi-Fan Yang[1,3,†], Yaowen Hu[1,3,†]

[1]State Key Laboratory for Mesoscopic Physics and Frontiers Science Center for Nano-optoelectronics, School of Physics, Peking University, Beijing 100871, China

[2]Department of Electrical Engineering & State Key Laboratory of Terahertz and Millimeter Waves, City University of Hong Kong, Kowloon, China

[3]Collaborative Innovation Center of Extreme Optics, Shanxi University, Taiyuan 030006, China

[†]Corresponding authors: leonardoyoung@pku.edu.cn; yaowenhu@pku.edu.cn;

## Abstract

Soliton microcombs coherently connect optical and microwave frequencies, but practical integrated systems require resonators that combine anomalous dispersion, high optical quality and long-term stability. Thin-film lithium niobate (TFLN) is well suited to such systems because it combines Kerr nonlinearity, high-speed electro-optic control and second-order frequency conversion enabled by periodic poling. Yet all TFLN soliton microcombs reported to date have used uncladded resonators. Adding a dielectric top cladding changes the waveguide dispersion and can introduce additional optical loss, whereas exposed lithium-niobate waveguides are susceptible to contamination and environmental degradation. Here we demonstrate the first fully cladded TFLN soliton microcombs. Joint engineering of the lithium-niobate film thickness, etch depth and waveguide geometry recovers anomalous dispersion after $SiO_2$ overcladding, while optimized etching and cladding deposition preserve high optical quality ($Q$) factors. Wavelength-selective pulley coupling is designed to suppress Raman oscillation and enables stable soliton generation. The resulting resonators support single-soliton states across multiple resonator radii, with comb spectra spanning more than 300 nm, while retaining their $Q$ factors and comb performance after two months under ambient conditions. We further implement two-point optical frequency division, reducing the repetition-rate phase noise by more than 45 dB. Our results demonstrate that fully cladded TFLN soliton microcombs can support stable, low-noise operation for microwave photonics, precision metrology, optical frequency synthesis and quantum information science.

# Introduction

Dissipative Kerr solitons in optical microresonators generate broadband, mutually coherent frequency combs that connect optical and microwave frequencies within a chip-scale device[1,2]. Such soliton microcombs have enabled advances in optical communications[3-7], low-noise microwave generation[8-16], precision spectroscopy[17,18], ranging[19-21] and frequency metrology[22,23]. Extending soliton microcombs towards integrated frequency systems requires not only Kerr-comb generation, but also fast tuning and stabilization, nonlinear frequency conversion and low-loss photonic functions[24]. TFLN offers these capabilities on the same photonic platform[25]. Its Kerr nonlinearity supports soliton generation[26], its strong electro-optic response enables high-speed control[27-32], and periodic poling provides $\chi^{(2)}$ frequency conversion[33-35]. These properties make TFLN particularly well suited to integrated microwave photonics and optical frequency synthesis[36-38].

Despite these advantages, all TFLN soliton microcombs reported so far have used uncladded resonators[26,39-50], a configuration that limits large-scale integration and long-term system stability. Adding a dielectric top cladding changes the optical-mode confinement and shifts the waveguide dispersion, making it difficult to obtain the anomalous dispersion required for bright dissipative Kerr solitons[2]. Cladding deposition can also introduce additional scattering and absorption loss, reducing the optical $Q$ factor and increasing the threshold for parametric oscillation. Uncladded resonators avoid these penalties, but leave the lithium-niobate surface exposed to contamination and environmental degradation, which can gradually degrade device performance. This trade-off has prevented TFLN soliton microcombs from combining the optical properties required for soliton generation with the long-term stability needed for packaging and practical operation.

Here we demonstrate the first fully cladded TFLN soliton microcombs. We increase the lithium-niobate film thickness and optimize the etch depth and waveguide geometry to recover anomalous dispersion after $SiO_2$ overcladding, while improved fabrication process yields high intrinsic $Q$ factors sufficient for soliton generation. Wavelength-selective pulley coupling[46,51] is designed to further suppress Raman oscillation[52,53] without sacrificing the high-$Q$ pump resonance. Single-soliton states are obtained in resonators with three radii, with optical spectra spanning more than 300 nm. After two months under ambient conditions, the fully cladded devices retain both their $Q$ factors and soliton-comb performance, whereas otherwise comparable uncladded resonators show a substantial decrease in intrinsic $Q$ factor and no longer support soliton-comb generation under the same conditions. Delayed self-heterodyne measurements further show low repetition-rate phase noise. Finally, we characterize the repetition-rate phase noise and implement two-point optical frequency division (OFD) by referencing the microcomb to two cavity-stabilized optical frequencies, suppressing repetition-rate phase noise by more than 45 dB at low offset frequencies.

These results demonstrate the long-term stability and coherence of fully cladded TFLN soliton microcombs for integrated frequency synthesis and low-noise microwave photonics.

# Results

## Dispersion engineering and fabrication of fully cladded TFLN resonators

We first examine how the top cladding affects the dispersion of TFLN microring resonators. Figure 1b,c shows the calculated integrated dispersion for different lithium-niobate film thicknesses and etch depths. For the widely used 600-nm-thick lithium-niobate film and waveguide width of 1.2 μm, adding a $SiO_2$ top cladding shifts the dispersion towards the normal regime over a broad wavelength range, preventing the anomalous dispersion required for bright-soliton formation. Increasing the film thickness provides additional freedom to control the optical-mode confinement and compensate for the dispersion shift introduced by the cladding. With a 900-nm-thick lithium-niobate film, suitable combinations of etch depth and waveguide geometry recover anomalous dispersion while maintaining strong optical confinement (Supplementary Information S1).

Based on this design, we fabricate fully cladded TFLN microring resonators on z-cut lithium-niobate-on-insulator wafers. The devices use a 900-nm-thick lithium-niobate film with a partially etched waveguide geometry, followed by deposition of a $SiO_2$ top cladding layer (Supplementary Information S2.1). The resulting waveguide geometry supports anomalous dispersion after cladding, while the etching and cladding processes are separately optimized to minimize additional optical loss and preserve high $Q$ factors. Top-view and cross-sectional scanning electron micrographs of the fabricated resonators show smooth waveguide sidewalls and a well-defined cross-sectional profile (Fig. 1d).

## Resonator characterization and soliton generation

We first characterize a fully cladded TFLN microring resonator with a radius of 120 μm. The normalized transmission spectrum and $Q$-factors as a function of wavelength are shown in Figs. 2a and 2b, respectively. The $Q$-factors are extracted using a Mach–Zehnder interferometer for frequency calibration. The intrinsic $Q$-factor of the pump mode is measured as $1.87 \times 10^6$, confirming that the $SiO_2$ cladding process preserves the high optical quality required for nonlinear optical interactions.

Competing Raman oscillation can hinder Kerr soliton generation in lithium niobate[52,53]. We use a wavelength-selective pulley coupler (Fig. 1d) to increase the external coupling rate of long-wavelength Raman-shifted modes. As shown in Fig. 2a,b, the resonances at longer wavelengths exhibit reduced coupling $Q$ factors and shallower extinction depths compared with the shorter wavelengths, indicating enhanced external coupling rate of the Raman-shifted modes. This mode-selective coupling strategy effectively suppresses Raman-assisted processes by raising the Raman-oscillation threshold while preserving the high intrinsic *Q*-factor of the pump mode.

We next measure the dispersion of the fully cladded resonator (Supplementary Information S2.2). The measured cold-cavity free spectral range (FSR) is $D_1/2\pi=169.326$ GHz, and second-order dispersion is $D_2/2\pi=1.98$ MHz. The integrated dispersion, $D_{\text{int}}/2\pi=\omega_\mu/2\pi-\omega_0/2\pi-\mu D_1/2\pi$, where $\omega_\mu$ is the resonance frequency of the $\mu$-th mode, $\omega_0$ is the resonance frequency of the pump mode, agrees well with the theoretical prediction over the measured spectral range (Fig. 2c), confirming the accuracy of the dispersion design and the presence of the anomalous dispersion regime required for soliton formation.

To generate soliton microcombs, we scan the pump laser from the blue-detuned side toward the red-detuned side of the resonance. A characteristic step-like transition in the transmitted comb power was observed (inset in Fig. 2c), indicating soliton generation. By stabilizing the pump detuning within the soliton existence range, both single-soliton state and two-soliton states were obtained. The corresponding optical spectra are shown in Fig. 2d. The single-soliton spectrum exhibits a smooth $\text{sech}^2$-shaped envelope, consistent with the expected spectral profile of dissipative Kerr solitons[2]. In contrast, the two-soliton spectrum displays periodic interference fringes superimposed on the $\text{sech}^2$ envelope, originating from coherent interference between the two intracavity pulses.

## Long-term stability and scalability of fully cladded TFLN soliton microcombs

A major advantage of the fully cladded architecture is its ability to protect the TFLN resonator from environmental degradation while preserving the optical properties required for soliton generation. To evaluate the long-term stability of the devices, we monitored the performance of fully cladded TFLN resonators before and after two months exposure to ambient laboratory conditions.

The fully cladded device was stored under ambient laboratory conditions for two months without additional protection. After this period, its intrinsic *Q* factor remained essentially unchanged at $1.86\times10^6$, and the soliton-comb spectrum showed no measurable degradation (Fig. 2e). These measurements demonstrate that both the optical properties of the resonator and its soliton-comb performance remain stable after prolonged ambient exposure.

For comparison, we fabricated uncladded devices using the same fabrication process but without the top $SiO_2$ cladding layer. Immediately after fabrication, these devices show comparable optical performance, with an intrinsic *Q* factor of approximately $2.55\times10^6$, and readily support soliton generation (Fig. 2f(i)). However, after two months of ambient exposure, the intrinsic $Q$ factor decreased to approximately $0.5×10^6$ (Supplementary Information S2.3), accompanied by the disappearance of the soliton microcomb state (Fig. 2f(ii)). This significant degradation in optical $Q$ factor significantly increases the threshold power required for parametric oscillation[54], which scales approximately inversely with the square of the optical $Q$ factor. Consequently, the increased threshold prevents stable soliton formation under the available pump power. The contrast between the fully cladded and uncladded devices directly shows the benefit of the top cladding for maintaining long-term soliton-comb operation.

Beyond long-term environmental stability, the fully cladded architecture is compatible with different resonator geometries. We further fabricated microring resonators with radii of 100 μm and 80 μm and characterized their dispersion profiles, optical quality factors, and soliton microcomb generation performance (Fig. 3a–d). Both devices exhibit anomalous dispersion and support stable single-soliton generation, producing optical spectra spanning more than 300 nm. The successful realization of soliton states across multiple resonator geometries confirms the robustness and scalability of the fully cladded TFLN platform.

## Coherence characterization

Beyond long-term environmental stability, the coherence properties of soliton microcombs are critical for applications in precision microwave generation and frequency synthesis. Because the repetition rates of these resonators lie beyond the direct measurement range of standard electronic phase-noise instruments, the repetition-rate phase noise of the fully cladded soliton microcombs was measured using a delayed self-heterodyne interferometer[44,55] (Fig. 3e). The interferometer uses a 5-km fiber delay and an 80-MHz acousto-optic frequency shift to convert optical phase fluctuations into radio-frequency heterodyne signals. The first-order diffracted optical signal from the acousto-optic modulator (AOM) was recombined with the un-diffracted light after polarization adjustment using a fiber polarization controller (FPC). The resulting interference signal was then split into two channels after two fiber Bragg gratings (FBGs), which selectively filtered out the +3rd and -3rd comb lines, respectively. Then, the interference signals were recorded using two photodetectors (PDs) and then recorded on an oscilloscope. The instantaneous frequency fluctuations were extracted through Hilbert-transform-based phase demodulation, allowing the single-sideband (SSB) phase noise power spectral density of the repetition-rate frequency to be directly evaluated. To mitigate etalon ripples from the 5 km delayed fiber, the measured phase noise was sampled at discreate frequencies.

Figure 3f shows the measured repetition-rate phase noise for soliton microcombs generated in resonators with three different radii. All three devices exhibit low phase noise, reaching approximately −100 dBc/Hz at a 100 kHz offset frequency and −130 dBc/Hz at a 1 MHz offset frequency. These measurements confirm the high coherence of soliton microcombs generated in fully cladded TFLN resonators.

## Optical frequency division with a fully cladded TFLN soliton microcomb

Optical frequency division provides a direct approach for transferring the stability of ultra-stable optical references to the comb repetition rate. While OFD has been demonstrated using other integrated photonic platforms[8,13-16,56], its implementation on TFLN soliton microcombs has remained unexplored.

Here we use our fully cladded TFLN soliton microcomb for optical frequency division (Fig. 4a), demonstrating the potential of system-level integration and applications. Two fiber lasers operating near 1,540 nm and 1,560 nm are independently stabilized to two distinct modes of a high-$Q$ $MgF_2$ crystalline resonator via the Pound–Drever–Hall (PDH) locking technique, serving as the optical frequency references. The comb lines nearest to these two wavelengths are filtered and combined with the corresponding reference lasers. The resulting beat-note frequencies are mixed and processed to generate the OFD error signal, which is fed back to the pump laser actuator, thereby transferring the optical frequency stability to the repetition rate of the TFLN soliton microcomb (Supplementary Information S3). The optical spectrum of the soliton microcomb together with the two reference tones is shown in Fig. 4b.

The phase noise performance of the repetition-rate frequency was characterized before and after activating the OFD stabilization loop (Fig. 4c). In the free-running state, the repetition-rate phase noise at low offset frequencies is especially dominated by technical noise from the pump laser and environmental perturbation. Once the OFD loop is engaged, the repetition rate becomes referenced to the $MgF_2$-based optical reference, with a non-uniform reduction of the phase noise across the offset frequencies. As a result, the phase noise is suppressed by more than 45 dB at low offset frequency range. The successful implementation of OFD on a fully cladded TFLN soliton microcomb demonstrates the capability of this platform for transferring optical frequency stability into the microwave domain.

## Discussion and conclusion

We have demonstrated the first fully cladded TFLN soliton microcombs, overcoming a long-standing challenge in the integration of TFLN-based frequency comb platforms. By combining dispersion engineering with an optimized fabrication process, we simultaneously achieved anomalous dispersion, high optical $Q$ factors, Raman-process suppression and environmental protection through a $SiO_2$ top cladding layer. Single-soliton states are obtained at various resonator radii. Unlike conventional uncladded TFLN soliton microcombs, which suffer from surface degradation and environmental contamination, the fully cladded devices maintained both their $Q$ factors and comb performance after two months of exposure to ambient laboratory conditions. This enhanced robustness represents an important step toward practical packaging and long-term deployment of TFLN soliton microcomb systems.

Beyond robust soliton generation, we demonstrate that fully cladded TFLN soliton microcombs preserve the coherence properties required for precision applications. The low repetition-rate phase noise and successful implementation of two-point optical frequency division using ultra-stable optical references highlight the potential of this platform for integrated frequency synthesis and microwave photonics.

The fully cladded architecture established in this work provides a pathway toward practical and multifunctional TFLN photonic systems. Further integration of compact pump sources, stabilization elements and electro-optic control could enable fully packaged and turnkey[57] TFLN soliton microcomb systems, providing compact frequency references and low-noise microwave generation with improved robustness and stability. The present z-cut TFLN platform could further be combined with periodic poling to simultaneous exploit Kerr and $\chi^{(2)}$ nonlinearities[58], opening opportunities for broadband frequency conversion, optical parametric processes, and quantum frequency manipulation within a single integrated platform. Extending the fully cladded fabrication approach to x-cut TFLN could further enable the integration of Kerr soliton generation with the strong electro-optic response of lithium niobate in a packaged architecture[59]. Such Kerr–electro-optic integrated platforms may enable actively stabilized soliton sources, rapidly reconfigurable frequency synthesis, programmable photonic signal processors. In combination with engineered $\chi^{(2)}$ interactions, this multifunctional platform may also provide new opportunities for integrated quantum photonics[60,61] , including the generation and manipulation of nonclassical states of light[62,63] and integrated quantum light sources[64,65].

Overall, our work establishes fully cladded TFLN soliton microcombs as a robust and versatile photonic platform that bridges nonlinear optics, microwave photonics and quantum technologies, paving the way toward compact, scalable and multifunctional integrated frequency systems.

**Materials and methods:** Supplementary Information is available for this paper, providing details of the mode distribution simulation, fabrication process, additional data and details of the experiment.

**Acknowledgements:** This research is supported by National Key Research and Development Program (2023YFB3211200), Innovation Program for Quantum Science and Technology (2024ZD0302500, 2024ZD0302501, 2024ZD0301600), National Science Foundation of China (NSFC-12474321). The fabrication in this work is supported by the Micro/nano Fabrication Laboratory of Synergetic Extreme Condition User Facility (SECUF) and the Advanced Photonics Integrated Center of Peking University.

**Author contributions:** M.W. and Y.H. conceived the project. M.W. performed the TFLN comb measurements and data processing. M.W. fabricated the TFLN chip with C.C. assisting. M.W. and X.L. performed OFD measurements with Z.X. assisting. H.Z., Zh.L., Y.L., Ze.L. and Z. Z helped the projects. M.W. and Y.H. wrote the manuscript with contributions from all authors. Y.H., Q.-F.Y., C.W. supervised the project.

**Conflict of interests:** The authors declare no competing interests.

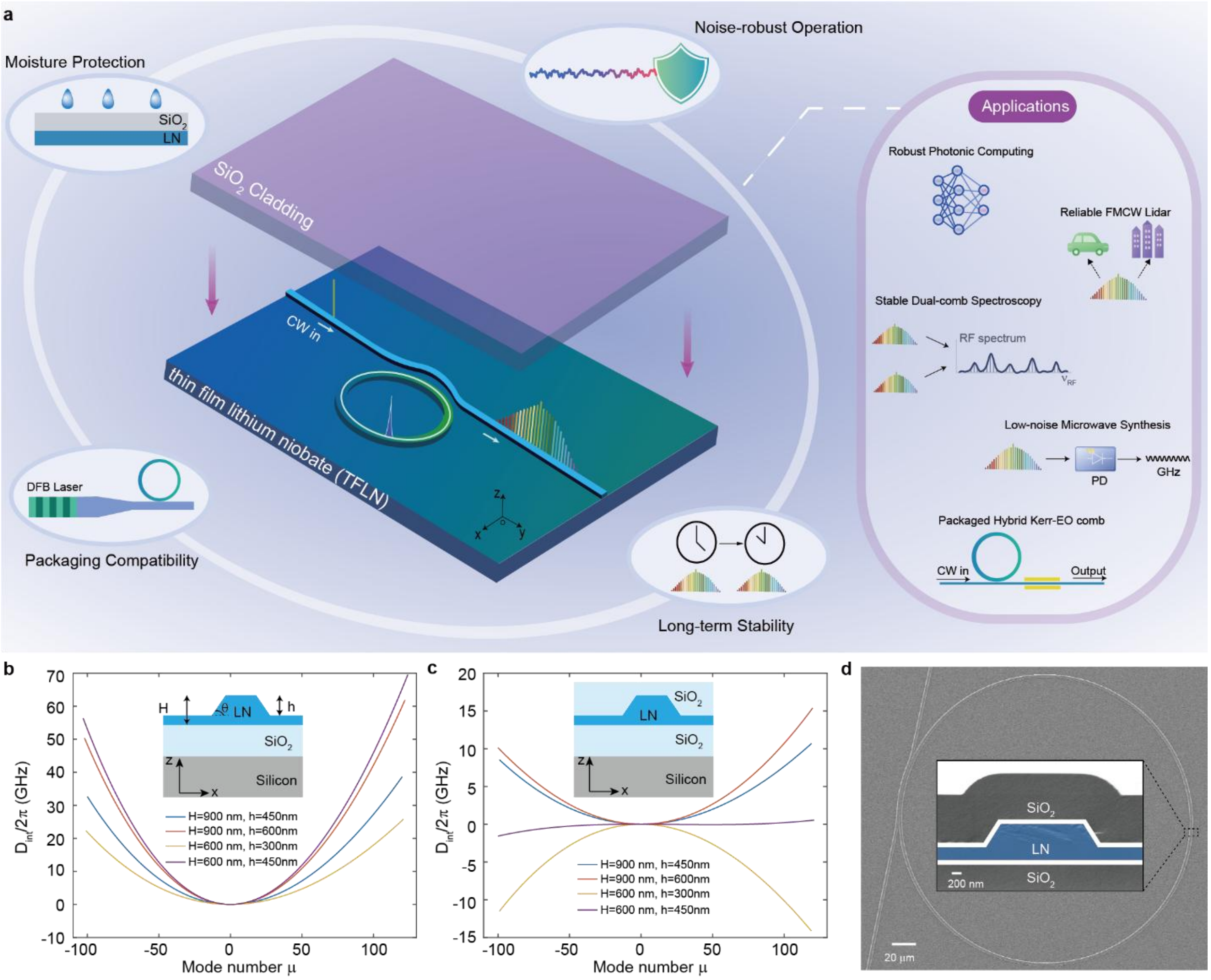

**Figure 1 | Fully cladded TFLN soliton microcomb platform and dispersion engineering. a,** Schematic of the fully cladded TFLN soliton microcombs and its potential applications. **b,c,** Calculated integrated dispersion for uncladded devices and fully cladded devices with various LN film thickness and etch depths. The calculations assume a ring radius of 120 μm and a waveguide width of 1.2 μm. **d,** Scanning electron microscopy image of a fully cladded device in the top-view and cross-sectional structures.

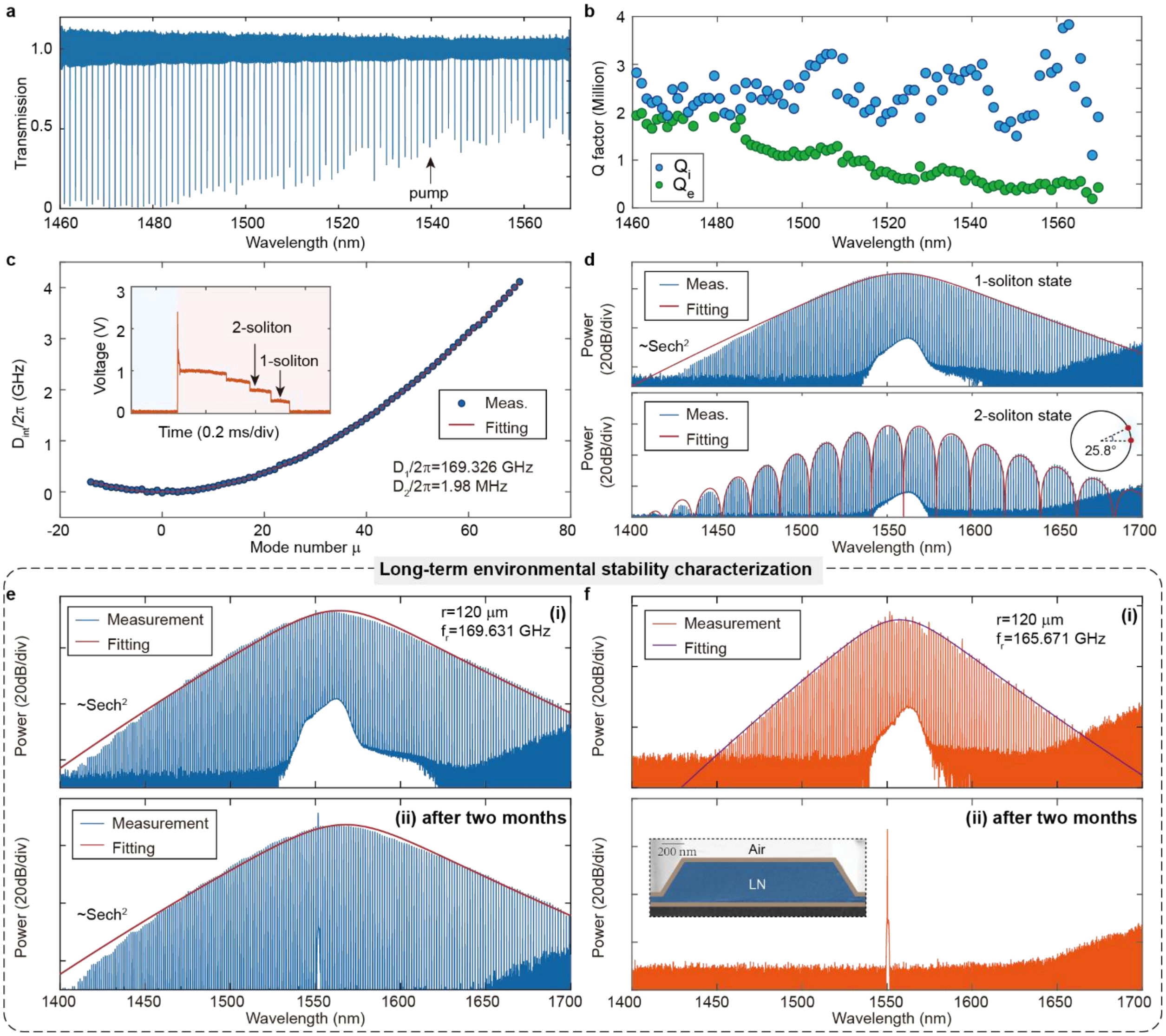

**Figure 2 | Characterization of a fully cladded TFLN soliton microcomb with a 120-μm-radius resonator. a,** Normalized transmission spectrum. **b,** Measured intrinsic and coupling $Q$-factors as a function of wavelength. **c,** Measured integrated dispersion with the theoretical fitting curve. Inset: transmitted comb power during pump laser scanning, showing the characteristic soliton step transition. **d,** Optical spectra of single- and two-soliton states. **e,f,** Long-term environmental stability comparison between fully cladded and uncladded devices. Optical spectra are measured **(i)** before and **(ii)** after two months exposure to ambient laboratory conditions.

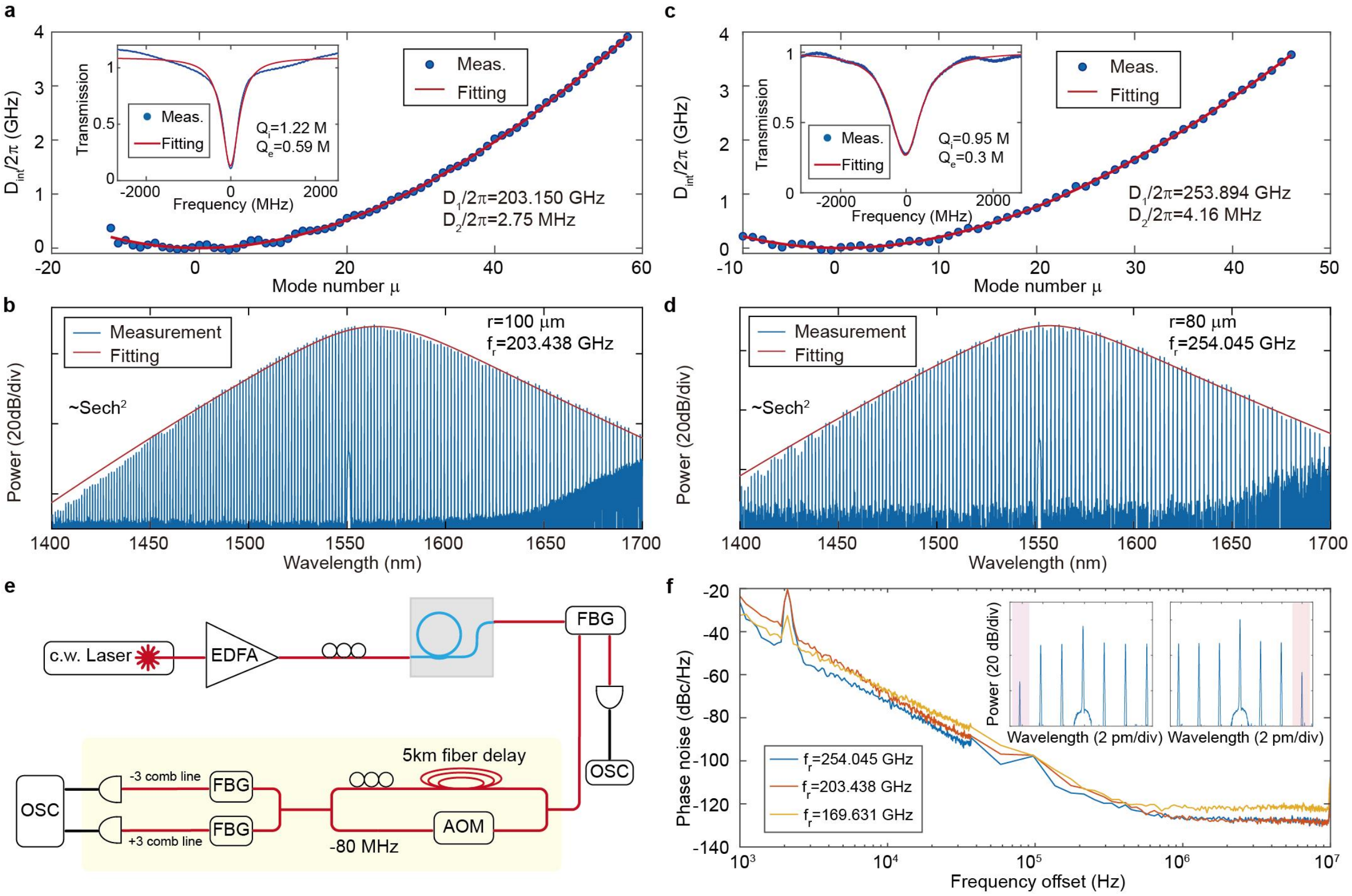

**Figure 3 | Soliton microcombs generation and coherence characterization of fully cladded TFLN devices. a,c,** Measured integrated dispersion profiles for resonators with radii of 100 μm and 80 μm, respectively. Inset: Q-factor characterization of the pump mode. **b,d,** Optical spectra of the generated single soliton microcombs for resonators with radii of 100 μm and 80 μm. **e,** Experimental setup for delayed self-heterodyne characterization of repetition-rate phase noise. EDFA, erbium-doped fiber amplifier. FBG, fiber Bragg grating. OSC, oscilloscope. AOM, acousto-optic modulator. **f,** Single-sideband phase noise power spectral density for resonators with three different radii.

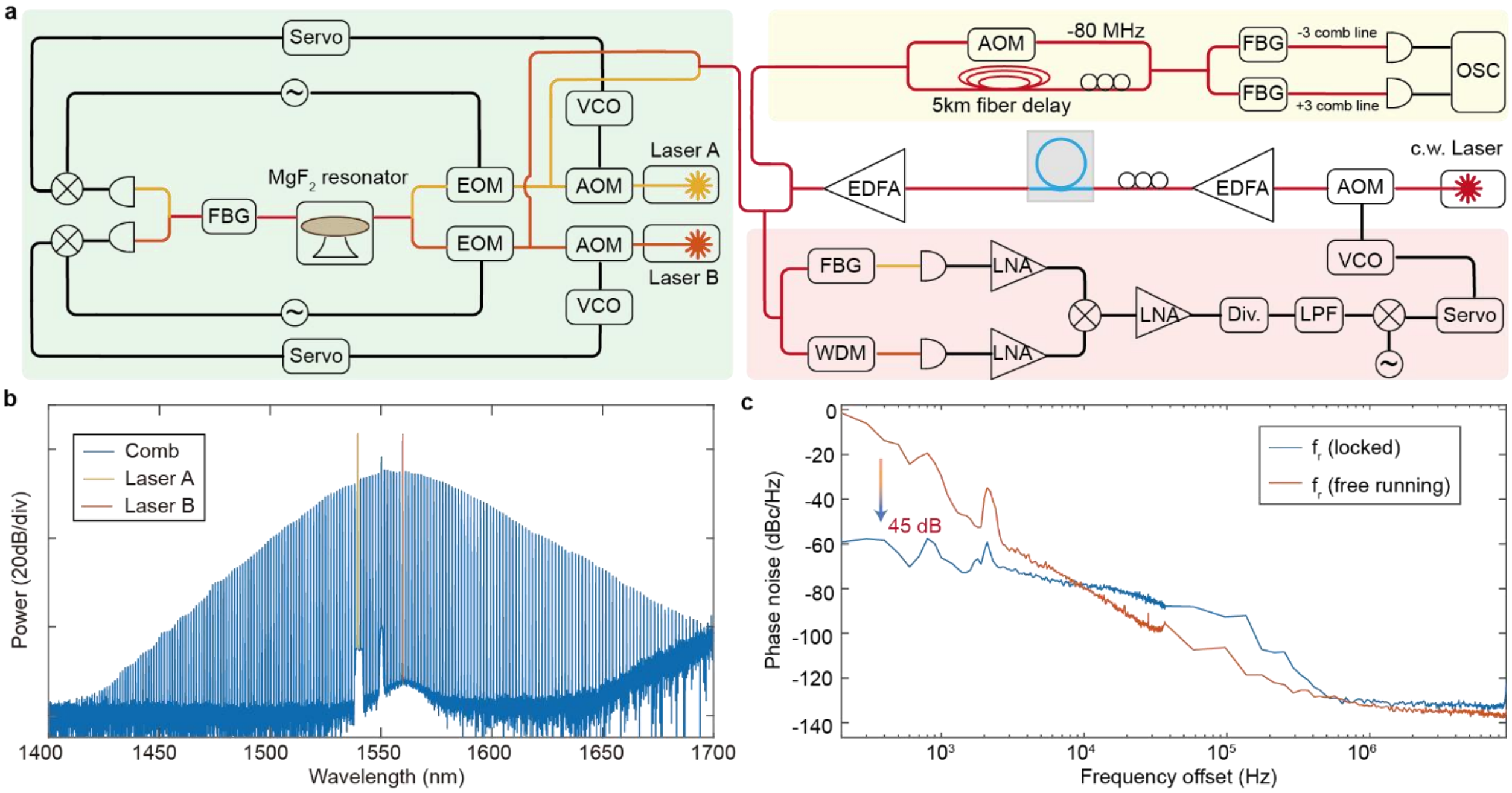

**Figure 4 | Two-point optical frequency division using fully cladded TFLN soliton microcombs.** **a,** Experimental setup. Two optical reference lasers are stabilized to the same high-$Q$ $MgF_2$ crystalline resonator through Pound–Drever–Hall (PDH) locking technique, and two comb lines are phase-locked to the references to stabilize the repetition-rate frequency. AOM, acousto-optic modulator. EOM, electro-optic modulator. FBG, fiber Bragg grating. VCO, voltage-controlled oscillator. OSC, oscilloscope. EDFA, erbium-doped fiber amplifier. LNA, low-noise amplifier. Div, divider. LPF, low pass filter. **b,** Optical spectrum of the generated soliton microcombs together with the two reference lasers. **c,** Single sideband phase noise power spectrum density of the fully cladded devices with a radius of 120 μm at the free-running state and OFD locked state. The feature around 100 kHz in the locked state is associated with the servo-loop bandwidth.